\documentclass[runningheads,orivec]{llncs}
\spnewtheorem*{informaltheorem}{Theorem (informal)}{\bfseries}{\itshape}
\usepackage[T1]{fontenc}
\usepackage{lmodern}
\usepackage[english]{babel}
\usepackage{microtype}
\usepackage{amsmath,amssymb}
\usepackage[mathscr]{eucal}
\usepackage{booktabs}
\usepackage{braket}
\usepackage[linesnumbered,ruled,vlined,boxed,algo2e]{algorithm2e}
\usepackage[pdfusetitle,hidelinks]{hyperref}
\usepackage{xspace}
\usepackage{tablefootnote}
\spnewtheorem{fact}{Fact}[section]{\bfseries}{\itshape}
\spnewtheorem{assumption}{Assumption}{\bfseries}{\itshape}

\newcommand{\qcfedsgd}{Classical Server\xspace}
\newcommand{\qsfedsgd}{Quantum Server}

\newcommand{\CapQuFed}{QFedSGD\xspace}

\newcommand{\qmepp}{$\mathrm{QME}^{++}$\xspace}
\newcommand{\qmep}{$\mathrm{QME}^{+}$\xspace}
\newcommand{\keff}{\ensuremath{K_{\mathrm{eff}}}}

\newcommand{\thm}[1]{\hyperref[thm:#1]{Theorem~\ref*{thm:#1}}}
\newcommand{\cor}[1]{\hyperref[cor:#1]{Corollary~\ref*{cor:#1}}}
\newcommand{\defn}[1]{\hyperref[defn:#1]{Definition~\ref*{defn:#1}}}
\newcommand{\lem}[1]{\hyperref[lem:#1]{Lemma~\ref*{lem:#1}}}
\newcommand{\prop}[1]{\hyperref[prop:#1]{Proposition~\ref*{prop:#1}}}
\newcommand{\assum}[1]{\hyperref[assum:#1]{Assumption~\ref*{assum:#1}}}
\newcommand{\fig}[1]{\hyperref[fig:#1]{Figure~\ref*{fig:#1}}}
\newcommand{\tab}[1]{\hyperref[tab:#1]{Table~\ref*{tab:#1}}}
\newcommand{\algo}[1]{\hyperref[algo:#1]{Algorithm~\ref*{algo:#1}}}
\renewcommand{\sec}[1]{\hyperref[sec:#1]{Section~\ref*{sec:#1}}}
\newcommand{\append}[1]{\hyperref[append:#1]{Appendix~\ref*{append:#1}}}
\newcommand{\fac}[1]{\hyperref[fac:#1]{Fact~\ref*{fac:#1}}}
\newcommand{\lin}[1]{\hyperref[lin:#1]{Line~\ref*{lin:#1}}}
\newcommand{\prob}[1]{\hyperref[prob:#1]{Problem~\ref*{prob:#1}}}

\renewcommand{\arraystretch}{1.25}

\def\>{\rangle}
\def\<{\langle}

\newcommand{\R}{\mathbb{R}}

\newcommand{\E}{\mathop{\mathbb{E}\kern0pt}\nolimits}

\newcommand{\tO}{\widetilde{\mO}}
\newcommand{\mO}{\mathcal{O}}

\def\:{\hbox{\bf:}}

\SetKwInput{KwInput}{Input} 
\SetKwInput{KwParameter}{Parameters}                %
\SetKwInput{KwOutput}{Output}              %
\SetKwInput{KwReturn}{Return}

\let\oldnl\nl
\newcommand{\nonl}{\renewcommand{\nl}{\let\nl\oldnl}}

\def\andname{\hspace*{-0.5em},}

\title{QFedSGD: A Quantum Federated SGD with Bounded Latency}
\titlerunning{QFedSGD}
\newif\ifanonymous
\anonymousfalse
\ifanonymous
  \author{Anonymous Author(s)}
  \authorrunning{Anonymous Author(s)}
  \institute{Anonymous Institution}
\else
  \author{Saurav Awasthi\and
    Debajyoti Bera\and Bapi Chatterjee}
  \authorrunning{S. Awasthi, D. Bera, B. Chatterjee}
  \institute{Indraprastha Institute of Information Technology, New Delhi\\
    \email{saurava@iiitd.ac.in, dbera@iiitd.ac.in, bapi@iiitd.ac.in}}
\fi
\begin{document}
\raggedbottom
\maketitle

\begin{abstract}
	Federated optimisation enables training machine learning models over distributed and heterogeneous clients while preserving data locality and privacy. Recent works in quantum computing have demonstrated provable speedup for stochastic gradient-based optimisation in an oracle-based setting using quantum variance reduction techniques.
    In this work, we study whether such quantum advantages extend to the federated settings. We present QFedSGD, a quantum federated stochastic gradient descent algorithm for a distributed network of a quantum server and quantum clients. Our algorithm retains the quantum speedup over classical federated SGD, does not use quantum communication channels, and guarantees a worst-case latency bound. QFedSGD is powered by a QME++, a quantum algorithm to reduce the mean and variance of a multi-dimensional output of a quantum process. We also present a pluggable secure aggregation module that preserves client privacy but at the cost of pre-shared entangled qubits. Our results suggest that quantum resources may offer attractive advantages in distributed optimisation.
\end{abstract}

\section{Introduction}\label{sec:intro}

Distributed training is central to scaling machine learning across multiple computing devices. Federated learning adds the requirement that training data remain at the participating clients, whose local data distributions may be heterogeneous~\cite{mcmahan2017communication}. This setting is motivated by data
locality and privacy constraints. Stochastic optimisation is a workhorse for such
training. Recent quantum algorithms have improved the (query) complexity of stochastic gradient descent (SGD) in appropriate dimension and accuracy regimes. In this work, we extend these improvements to the federated setting with additional guarantees on communication, latency, and privacy.

We consider $K$ quantum-enabled clients with local objectives $f_k$ and equipped with quantum stochastic gradient oracles (QSGOs)~\cite{sidford2024quantumspeedupsstochasticoptimization} to generate superpositions over local gradients. The expected output of a QSGO encodes an unbiased stochastic gradient of its local objective, and the number of QSGO calls ({\it aka.} query complexity) generalises the sample complexity of (classical) stochastic algorithms. 
The clients and the server wish to minimise the global objective $f(w)=\sum_{k=1}^K p_k f_k(w)$, where $w\in\mathbb R^d$, $d$ denotes the dimension, and $p_k$'s denote non-negative normalised client weights. We prefer to keep the client-server-client communication strictly classical.
Our analysis assumes full client participation, an $L$-smooth objective function, and bounded variance on the QSGO output.

The motivation behind this work is a quantum stochastic optimisation algorithm, albeit for a centralised setup, by Sidford and Zhang~\cite{sidford2024quantumspeedupsstochasticoptimization}. 
With coherent access to QSGO and its inverse, they design a quantum mean estimation algorithm to estimate the gradient more efficiently than classical sample averaging in the relevant parameter regime. The core of their algorithm is a variance-reduction procedure that combines mean
estimates through multilevel Monte Carlo (MLMC) to obtain an unbiased estimate
with a prescribed variance.
To reduce the variance from $\sigma^2$ to $\epsilon^2$ it uses
$\widetilde{\mathcal O}(\sigma\sqrt d/\epsilon)$ expected queries, compared
with $\tO(\sigma^2/\epsilon^2)$ samples for classical averaging.
This is a quadratic improvement in the inverse of the targeted accuracy for a fixed dimension.

A classical federated SGD algorithm (FedSGD) requires each client to sample a gradient in a manner such that it is an unbiased estimator of the gradient of the client's local objective. Once those gradients are transferred to the server, the latter simply computes the average gradient, and this turns out to be an unbiased estimator of the gradient of the global objective. The estimated gradient is used to update the model weights, which are then announced to the clients. It is known that $\Theta(L\Delta/\epsilon^2)$ such SGD iterations are sufficient to guarantee convergence to the global objective with $\epsilon$ accuracy~\cite{ghadimi}; here the smoothness constant $L$ and initial-optimality-gap $\Delta=f(w^0)-\inf_w f(w)$ are assumed to be known constants.

It is easy to design a quantum federated SGD algorithm by combining the two above approaches (see ``Quantum server+VR'' in Table~\ref{tab:intro-resources}). Equipped with QSGO, each client can coherently prepare a superposition of gradient states and communicate it to a quantum-enabled server, which can then compute their mean to output an unbiased global stochastic gradient.
The server can therefore apply quantum variance reduction to produce an estimate with a target accuracy $\epsilon$ over $O(L\Delta/\epsilon^2)$ iterations. The number of queries by each client per SGD iteration is $\widetilde{\mathcal O}(\sigma\sqrt d/\epsilon)$, compared to
$\mathcal O(\sigma^2/\epsilon^2)$ samples for classical minibatch SGD with the same local variance targets~\cite{ghadimi}. Thus, the quantum bound is
smaller when $\sqrt d\,\epsilon\ll\sigma$, up to logarithmic factors. The additional dependency on $d$ turns out to be essential in a query-complexity setting~\cite{zhang2023quantumlowerboundsfinding}.

This construction retains the $\tO(\sigma \sqrt{d}/\epsilon)$ query guarantee of the centralised setting, but requires
a quantum communication channel between the clients and the server.
The variance-reduction described above incurs significant implementation overhead since it treats all the client operations as a huge single (distributed) unitary operator. It turns out that all of this is overkill.

Instead of the server, let each client apply quantum variance reduction to its own QSGO, using a common upper bound of $\sigma^2$ on its variance, perform a measurement, and then send the resulting classical gradient estimate to the
server, now classical (see ``Classical server + Client VR'' in Table~\ref{tab:intro-resources}). The server averages these estimates and updates the model.
Conditional independence across the clients preserves unbiasedness and bounds the aggregate variance by
$\sum_k p_k^2\epsilon_k^2$, where $\epsilon_k^2$ is client $k$'s local target
variance. Setting $\epsilon_k$ as the desired global accuracy $\epsilon$, this can be upped bounded by $\epsilon^2 \sum_k p_k^2 \le \epsilon^2$. Thus, the number of SGD iterations remains unchanged.
However, each iteration now involves a single round of client-server communication unlike $O(\tfrac{\sigma\sqrt{d}}{\epsilon^3})$ rounds for the earlier quantum-server setting arising due to the server running variance-reduction.

\begin{table}[!htbp]
    \caption{Resource bounds for different (federated) SGD implementations.
        $\sigma^2$ denotes a common variance bound and
        $0<\epsilon\leq\sigma$ represents the desired accuracy of gradient
        estimates. The number of SGD iterations is $\Theta(\epsilon^{-2})$
        for constant $L$ and $\Delta$. ``Work'' denote the number of
        QSGO calls (quantum) or samples (classical) for each client per
        SGD iteration. ``Communication rounds'' denote the number of
        client-server-client rounds for each client per SGD iteration.
        Latency indicates the time the server must wait between two SGD
        iterations; we measure it as the largest number of queries
        (quantum) or samples (classical) used by any client.
        All entries are expected $\widetilde{\mathcal O}$ upper bounds
        except those in \textbf{bold}, which indicate
        \textbf{worst-case bounds}.
        Comparison should be made for parameters satisfying
        $\sqrt d\,\epsilon\ll\sigma$.}
    \label{tab:intro-resources}
    \centering
    \small
    \setlength{\tabcolsep}{2pt}
    \renewcommand{\arraystretch}{1.5}
    \begin{tabular}{@{}lcccc@{}}
        \toprule
        Algorithm
         & \shortstack{Quantum                                                        \\comm.}
         & Work
         & \shortstack{Comm.                                                          \\rounds}
         & Latency                                                          \\
        \midrule
        Classical FedSGD
         & No
         & $\dfrac{\sigma^2}{\epsilon^4}$
         & $\epsilon^{-2}$
         & $\dfrac{\sigma^2}{\epsilon^2}$
         \\
        Quan. centralised SGD~\cite{sidford2024quantumspeedupsstochasticoptimization}
         & N/A
         & $\dfrac{\sigma\sqrt d}{\epsilon^3}$
         & $\dfrac{\sigma\sqrt d}{\epsilon^3}$
         & $\dfrac{\sigma\sqrt d}{\epsilon}$                           
        \\
        \qsfedsgd+VR
         & Yes
         & $\dfrac{\sigma\sqrt d}{\epsilon^3}$
         & $\dfrac{\sigma\sqrt d}{\epsilon^3}$
         & $\dfrac{\sigma\sqrt d}{\epsilon}$                                           \\
        \qcfedsgd+Client VR
         & No
         & $\dfrac{\sigma\sqrt d}{\epsilon^3}$
         & $\epsilon^{-2}$
         & $\dfrac{K^{3/4}\sigma\sqrt d}{\epsilon}$
                                                     \\
        \CapQuFed
         & No
         & $\boldsymbol{\dfrac{\sigma\sqrt d}{\epsilon^3}}$
         & $\epsilon^{-2}$
         & ${\dfrac{\boldsymbol{\sigma}\boldsymbol{\sqrt d}}{\boldsymbol{\epsilon}}}$                                               \\
        \CapQuFed + SA
         & No
         & $\boldsymbol{\dfrac{\sigma\sqrt d}{\epsilon^3}}$
         & $\epsilon^{-2}$
         & ${\dfrac{\boldsymbol{\sigma}\boldsymbol{\sqrt d}}{\boldsymbol{\epsilon}}}$                                                    \\
        \CapQuFed + SA-Li+~\cite{li_privacy-preserving_2024}
         & Yes
         & $\boldsymbol{\dfrac{\sigma\sqrt d}{\epsilon^3}}$
         & $\epsilon^{-2}$
         & ${\dfrac{\boldsymbol{\sigma}\boldsymbol{\sqrt d}}{\boldsymbol{\epsilon}}}$                                                    \\
        \bottomrule
    \end{tabular}
\end{table}

Next, we shift our attention towards server latency. Distributed algorithms must also account for the server waiting for all
clients before updating the model. Each client in the above ``Classical server'' model run their own MLMC procedure which, in turn, sample an MLMC level from a geometric distribution, i.e., sample level $J$ with $\Pr(J=j)=2^{-j}$ for $j\geq1$. Consequently, the query cost grows as $\widetilde{\mathcal O}(2^{3j/4}\sigma\sqrt d/\hat\sigma)$ leading to a finite expected cost but the worst-case still remains unbounded, i.e., the slowest client can still take a long time compared to the others.
As a result, we can show that the expected round latency is 
$\widetilde{\mathcal O}(K^{3/4}\sigma\sqrt d/\epsilon)$;
the $K^{3/4}$ factor arises due to a union bound on the probability that the $t$-th client's MLMC level exceeds any particular threshold. The proof is deferred to be in the appendix~\ref{cor:latency}.

Thus, to achieve the best of both the federated algorithms described above, we propose \CapQuFed, in which the clients sample their MLMC level from a truncated geometric distribution.
This truncation introduces a bias, but we show that it can be controlled by selecting larger caps.
An analysis of SGD
with biased gradients then yields explicit choices of local accuracy targets
and MLMC caps that preserve convergence and bound complexity 
(see Theorem~\ref{thm:capqufed-convergence} and Table~\ref{tab:intro-resources}).

We also propose a secure aggregation (SA) module for \CapQuFed (it can be used with the ``Classical server + VR'' algorithm, as well as with any SGD algorithm that requires distributed mean estimation). The module uses a quantum addition algorithm proposed by Grover~\cite{Grover}, but, as we observe, it can be easily adapted to a distributed setting. The distributed addition algorithm assumes that all the parties, i.e., the server and the clients, share a $ K+1$-qubit generalised GHZ state $\tfrac{1}{\sqrt{2}}\big( \ket{0}^{\otimes K+1} + \ket{1}^{\otimes K+1} \big)$ -- maybe obtained from a third party, but the rest of the protocol is fairly lightweight and involves only one bit being communicated by each client to the server. Thus, the SA module proposes that the clients execute this protocol to add the sampled gradients at the server's end. We explain why the bits do not leak information about the gradients and address the additional error this method introduces into the gradient estimates.

\section{Related Works}
Earlier works on quantum federated learning~\cite{ren_toward_2025,uddin_quantum_2025} have broadly focused on the model performance, communication requirements, or privacy leakage. There has been extensive work on distributed training of parameterised quantum circuits and hybrid quantum models,
including federated quantum neural
networks~\cite{chen_federated_nodate,innan_fedqnn_2024,wang2023quantumfederatedlearning} and quantum
natural-gradient methods~\cite{qi_optimizing_2023}. 
When deployed over quantum channels, gradient exchange or parameter aggregation has uncovered new communication and security primitives, e.g., blind quantum computation~\cite{li_quantum_2021} and single-round training~\cite{zhao_non-iid_2023}. These directions emphasise
cryptographic and communication-theoretic advantages rather than
optimisation speed-ups, which has been the focus of this work.

Client data privacy is an additional requirement of federated learning compared with general-purpose distributed learning. Unfortunately, stochastic gradients have been shown to be vulnerable to privacy threats~\cite{gradient_inversion_carletti}. Secure aggregation (SA) protocols are designed to mitigate such attacks. 
A quantum protocol for gradient was recently proposed by Li et al.~\cite{li_privacy-preserving_2024}. Our SA module has guarantees similar to theirs; however, we do not require a quantum channel, unlike them. In Table~\ref{tab:intro-resources}, we compare our approach with a version of \CapQuFed using the SA algorithm proposed Li et al.

Our \CapQuFed algorithm employs MLMC to perform quantum mean estimation~\cite{Cornelissen_2022} similar to the QME+ and QVar algorithms proposed by Sidford and Zhang for their centralised quantum SGD algorithm~\cite{sidford2024quantumspeedupsstochasticoptimization}. However, to obtain tighter bounds, we design \qmepp (see Section~\ref{sec:qmepp}) for independently reducing the mean and variance of multi-dimensional random vectors.

\section{Preliminaries}
\label{sec:problem_def}

The concepts of quantum federated learning are borrowed directly from classical distributed machine learning. We say that the $i$-th client has data distribution $D_i$ over $\mathcal X\times\mathcal Y$ and 
$f_i(w)=\E_{(x,y)\sim D_i}[f(w;x,y)]$, where $w\in\mathbb R^d$, is its local objective function. A server orchestrates a protocol involving the clients to minimize $f(w)=\sum_{i=1}^K p_i f_i(w)$, with $p_i\geq0$ and $\sum_i p_i=1$. It is desirable for the protocol to involve fewer rounds of communication, data privacy, less work per client, and low latency; the last two are measured using sample complexity.

We assume each $f_i$ has an $L$-Lipschitz gradient; consequently,
\[
 f(v)\leq f(u)+\langle\nabla f(u),v-u\rangle
             +\frac L2\|v-u\|^2.
\]

Similar to the definition in Cornelissen et. al.~\cite{Cornelissen_2022} we define a Quantum Sampling Oracle($O_X$) for a random vector $X\in \mathbb{R}^d$ to be a unitary $O_X$ such that \[
O_X \ket{0} \rightarrow \sum_{\omega\in \Omega}\sqrt{Pr(\omega)}\ket{X(\omega)}
\] where $X(\omega)$ be the binary representation of the random variable $X$ in $d$-fixed point registers of sufficient precision. The oracle creates a state that upon measurement yields a random outcome of the random variable $X$ with its corresponding probability. We assume a specific type of quantum sampling oracle for our clients.
A quantum stochastic gradient oracle (QSGO) is a unitary operator satisfying
\[
 O_{f_i}\ket w\ket0
 =\ket w\sum_{g\in G_i}\sqrt{p_{f_i,w}(g)}\ket g,
\]
where $G_i\subset\mathbb R^d$ is a discrete set of encoded gradients
and $\{p_{f_i,w}\}_i$ is some probability distribution such that, for every $w$, a sample
$g_i\sim p_{f_i,w}$ is an unbiased estimator of the local gradient at $w$ with a bounded gradient.
\[
 \E[g_i]=\nabla f_i(w),\qquad
 \E\|g_i-\nabla f_i(w)\|^2\leq\sigma_i^2.
\]
We assume that both the oracle and its inverse are
available, and complexity is measured by the number of calls to them.

\section{\qmepp}\label{sec:qmepp}
An important ingredient of our approach is a quantum algorithm to estimate the mean of multi-dimensional random vectors~\cite{Cornelissen_2022,sidford2024quantumspeedupsstochasticoptimization}. The quantum multivariate mean estimation procedure developed originally by Cornellisen et. al.~\cite{Cornelissen_2022} outputs an estimator that satisfies a specified error bound with high probability. However, for various application we require an estimate that satisfies an expectation guarantee instead of a high-probability one. Sidford and Zhang developed the $\mathrm{QME}^+$ algorithm that outputs an estimate satisfying a mean-squared error bound (see Lemma~\ref{lem:qme-plus}).

\begin{table}[t]
    \caption{Comparison of algorithms for bias-variance reduction algorithms for a $d$-dimensional random variable $X\in \mathbb{R}^d$ with $\E\|X-\mu\|^2\le G^2$. The target variance and bias bounds are $s^2$ and $t$, respectively.}
    \label{tab:bvr}
    \centering
    \small
    \setlength{\tabcolsep}{10pt}
    \begin{tabular}{lccc}
        \toprule
        Algorithm & \shortstack{Expected \\ Queries} & \shortstack{Worst Case \\ Queries} & Guarantee \\
        \midrule
        $\mathrm{QME}^+$\cite{sidford2024quantumspeedupsstochasticoptimization} & $\widetilde{\mathcal{O}}(G\sqrt d/s)$\tablefootnote{The original paper\cite{sidford2024quantumspeedupsstochasticoptimization} doesn't compute it directly but it can be observed to be the same as the worst-case complexity.} & $\widetilde{\mathcal{O}}(G\sqrt d/s)$ & \shortstack{$\E\|\hat \mu-\mu\|^2\leq s^2$\\ $\|\E[\hat \mu]-\mu\|\le s$} \\ \hline
        $\mathrm{QVarR}$\cite{sidford2024quantumspeedupsstochasticoptimization} & $\widetilde{\mathcal{O}}(G\sqrt d/s)$ & Unbounded & \shortstack{$\E\|\hat \mu-\mu\|^2\leq s^2$\\ $\|\E[\hat \mu]-\mu\|=0$} \\ \hline
        $\mathrm{QME}^{++}$ & $\widetilde{\mathcal{O}}(G\sqrt d/s)$ & $\widetilde{\mathcal{O}}(G\sqrt d/t)$ & \shortstack{$\E\|\hat \mu-\mu\|^2\leq s^2$\\ $\|\E[\hat \mu]-\mu\|\le t$} \\ \hline
        Classical & NA & $\mathcal{O}(G^2/s^2)$ & \shortstack{$\E\|\hat \mu-\mu\|^2\leq s^2$\\ $\|\E[\hat \mu]-\mu\|=0$} \\ \hline
        \bottomrule
    \end{tabular}
\end{table}

\begin{lemma}[$\mathrm{QME}^{+}$~\cite{sidford2024quantumspeedupsstochasticoptimization}]
	\label{lem:qme-plus}
	Let $X$ be a $d$-dimensional random vector with mean
	$\mu:=\E[X]$ and $\E\|X-\mu\|^2\leq G^2$.
	Given access to its quantum sampling oracle $O_X$ and its inverse,
	for any $0<s\leq G$, the estimator $\widetilde{\mu}$ output by $\mathrm{QME}^{+}(O_X,s)$ satisfies
	\[
		\E\|\widetilde{\mu}-\mu\|^2\leq s^2
	\]
	using $\widetilde{\mathcal O}(G\sqrt d/s)$ oracle queries.
\end{lemma}

However, it turns out that $\widetilde{\mu}$ is not unbiased; in fact, the bias is at most $s$, which is the square root of the designed bound on the target variance.  An additional challenge is that the estimator's bias cannot be controlled independently of its variance. This is exactly the problem that we tackle in this section.

\begin{problem}[Bias-Variance Reduction]
    \label{prob:bvr}
    Let $X\in \mathbb{R}^d$ be a $d$-dimensional random variable and $\mu:=\E[X]$. Let $\E\|X-\mu\|^2\le G^2$ for some fixed $G>0$. Let $0<t\le s\le G\in \mathbb{R}$ be parameters. Given access to a quantum sampling oracle $O_X$, the goal is to output an estimator $\hat{\mu}$, satisfying 
    \[
        \E\|\hat{\mu}-\mu\|^2\le s^2,\qquad \|\E[\hat\mu]-\mu\|\le t.
    \]
\end{problem}

Observe that $\mathrm{QME}^+$ solves the problem for the special case where $t=s$ with $\widetilde{\mathcal O}(G\sqrt d/s)$ queries to the sampling oracle.

Sidford and Zhang, in the same work, proposed an algorithm called Quantum Variance Reduction (QVar) that outputs an unbiased estimate solving problem \ref{prob:bvr} for any $t>0$. Their approach first samples a geometric random variable $J$, then makes three calls to $\mathrm{QME}^+$ with three different $s_j$'s, calculated based on $J$, and combines the three outputs into a single estimate  $\widehat{\mu}$, which they show is an unbiased estimator of $\mu$. The expected query complexity of their algorithm is $\widetilde{\mathcal O}(G\sqrt d/s)$. Although the algorithm produces an unbiased estimator the runtime of the algorithm can be unbounded since the sampled levels $J$ can be unbounded. 

We address this issue in Algorithm \ref{algo:qmepp} by truncating the levels sampled by the algorithm to a fixed cap. This allows us to bound the worst-case queries made by the algorithm. The algorithm outputs a biased estimator but the bias can be controlled by choosing the caps for the truncated distribution suitably.

\begin{algorithm2e}
	\caption{\qmepp}
	\label{algo:qmepp}
	\LinesNumbered
	\DontPrintSemicolon
    \KwInput{Sampling oracle $O_X$, target variance $s^2$, sample cap $\bar J$}
    \KwOutput{An estimate $\hat{\mu}$ of $\E[X]$ with variance $\leq s^2$ and bias norm $\leq s_{\bar J}$}
    Set $q_{j}$ as in \eqref{eq:capped-levels} for $j=1, \dots, \bar J$\;
    $s_{j}\gets(s/10)2^{-3j/4}$
    for $j=0,\ldots,\bar J$\;
    $\tilde{\mu}_0\leftarrow\mathrm{QME}^+(O_X,s_0)$\;
	Randomly sample $j\in \set{1, \dots, \bar J}$ with probability $q_j$.\;
        $\tilde{\mu}_j\leftarrow\mathrm{QME}^+(O_X,s_j)$\;
        $\tilde{\mu}_{j-1}\leftarrow\mathrm{QME}^+(O_X,s_{j-1})$\;
        $\hat{\mu}\leftarrow\tilde{\mu}^{\mathrm{base}}_0+\frac{\tilde{\mu}_j-\tilde{\mu}_{j-1}}{q_j}$\label{lin:de-biasing}\;
        \Return $\hat{\mu}$\;
\end{algorithm2e}

The \qmepp{} procedure draws a level $J\in\set{1,\dots,\bar J}$ with probabilities
\begin{equation}\label{eq:capped-levels}
    q_{j}=\Pr(J=j)=\frac{2^{-j}}{Z},
    \qquad Z=1-2^{-\bar J},
\end{equation}
Conditional on $J=j$, the three calls to $\mathrm{QME}^+$ use independent randomness and accuracies $s_0$, $s_j$, and $s_{j-1}$, where
\begin{equation}
    \label{eq:target-error}
    s_j = \dfrac{2^{-3j/4}s}{10}
\end{equation}
The baseline estimate $\tilde\mu_0$ is independent of $J$ and of the two calls used for the correction. At $J=j$ the procedure returns
\begin{equation}
    \label{eq:truncated-estimator}
    \hat \mu = \tilde\mu_0 + \frac{\tilde\mu_j-\tilde\mu_{j-1}}{q_j}.
\end{equation}
\begin{lemma}\label{lem:qmepp-bias-variance}
Let $X\in \mathbb{R}^d$ be a random variable and $\mu:= \E[X]$. Let $\E\|X-\mu\|^2\le G^2$ for some $G>0$. Let $j\in\{1,\ldots,\bar J\}$ be sampled according to~\eqref{eq:capped-levels}. The estimate
in~\eqref{eq:truncated-estimator} satisfies
\[
    \E[\|\hat\mu - \mu\|^2]\le s^2, \qquad \|\E[\hat \mu]-\mu\|\le s_{\bar J}
\]
For $0<s\leq G$, its query count $Q$ satisfies
$\E[Q]=\widetilde{\mathcal O}(G\sqrt d/s)$
and, for every realisation,
$Q=\widetilde{\mathcal O}
(2^{3\bar J/4}G\sqrt d/s)$.
\end{lemma}

\begin{proof}
Taking expectation in \eqref{eq:truncated-estimator} we get
\[
    \E[\hat \mu] = \E[\tilde{\mu}_0] + \sum_{j=1}^{\bar J} q_j \frac{\E[\tilde{\mu}_j - \tilde{\mu}_{j-1}]}{q_j}.
\]
The sum telescopes to give $\E[\hat \mu] = \E[\tilde{\mu}_{\bar J}]$.
By Lemma~\ref{lem:qme-plus} and Jensen's inequality, we have 
\[
    \|\E[\hat \mu]-\mu\| \le s_{\bar J}
\]
Write
$D_{j}=\tilde \mu_j -  \tilde \mu_{j-1}$.
Lemma~\ref{lem:qme-plus} implies
$\E\|D_{j}\|^2\leq2s_{j}^2+2s_{j-1}^2
\leq(s^2/10)2^{-3j/2}$.
Since $1/q_{j}=Z2^j$ and $Z\leq1$,
\[
    \E\left\|\frac{D_{J}}{q_{J}}\right\|^2
    =\sum_{j=1}^{\bar J}
      \frac{\E\|D_{j}\|^2}{q_{j}}
    \leq\frac{s^2}{10(\sqrt2-1)},
\]
using $\sum_{j\geq1}2^{-j/2}=1/(\sqrt2-1)$.
Consequently,
\[
    \E\|\hat \mu- \mu \|^2
    \leq2s_{0}^2
      +2\E\left\|\frac{D_{J}}{q_{J}}\right\|^2
    \leq\left(\frac1{50}
      +\frac1{5(\sqrt2-1)}\right)s^2
    <s^2.
\]

Conditional on $J=j$, the query cost is
$\widetilde{\mathcal O}
(2^{3j/4}G\sqrt d/s)$,
giving the worst-case bound at $j=\bar J$.
Since $Z\geq1/2$,
$\E[2^{3J/4}]
=Z^{-1}\sum_{j=1}^{\bar J}2^{-j/4}
\leq2/(2^{1/4}-1)$.
The suppressed logarithmic factors grow at most polynomially
in $j$ and remain summable against $2^{-j/4}$, yielding the
expected query bound.
\end{proof}

\begin{corollary}
    For a given $0<t\le s\le G$ and a random variable $X\in \R^d$ with $\E\|X-\mu\|^2\le G^2$. Algorithm~\ref{algo:qmepp} with parameters $s, \bar J = \mathcal{O}\left(\log_2\left(\frac{s}{10t}\right)\right)$ solves Problem~\ref{prob:bvr} with expected queries $\widetilde{\mathcal{O}}(G\sqrt d/s)$ and in the worst case $\widetilde{\mathcal{O}}(G\sqrt d/t)$.
\end{corollary}
\begin{proof}
    The proof follows from Lemma~\ref{lem:qmepp-bias-variance} and the choice of $\bar J$.
\end{proof}

We summarise the solutions to the bias-variance reduction problem in Table~\ref{tab:bvr}. For the classical entry, the average of n independent samples of X is unbiased and has mean-squared error at most $G^2/n$. Taking $n=O(G^2/s^2)$ gives the stated guarantee.

\begin{algorithm2e}[t]
\small
\DontPrintSemicolon
\SetAlgoNoEnd
\caption{\CapQuFed}\label{algo:capqufed}

\KwIn{Initial model $w^0$, $L>0$,
weights $p_k\geq0$ with $\sum_k p_k=1$,
local QSGOs $O_{f_k}$ and their inverses,
variance bounds $\sigma_k^2$}
\KwParameter{Targets
$0<\epsilon_k\leq\sigma_k$ for $k\in[K]$, client caps $\bar J_k$, rounds $T$}
\KwOut{A randomly selected iterate $w^\tau$.}
\For{$t=0,\ldots,T-1$}{
    Broadcast $w^t$ to all clients\;

    \ForEach{client $k\in[K]$ \textbf{in parallel}}{
        $g_k^t \gets \mathrm{QME^{++}}(O_{f_k\mid w^t}, \epsilon_k, \bar J_k)$\;
        Send the classical vector $g_k^t$ to the server\;
    }

    Server receives all client estimates\;
    $g^t\gets\sum_{k=1}^K p_k g_k^t$\;
    $w^{t+1}\gets w^t-\frac1L g^t$\;
}

Independently sample $\tau$ uniformly from $\{0,\ldots,T-1\}$\;
\Return{$w^\tau$}\;
\end{algorithm2e}

\section{\CapQuFed}
\label{sec:capqufed}
In this section, we describe our \CapQuFed algorithm, which can be viewed as an adaptation of centralised SGD to a multiple-quantum-enabled client setting.
There key ingredient of the algorithm is to allow the clients to perform independent \qmepp subroutines. Taken together, this allows us to prove that our federated SGD process converges in $O(1/\epsilon^2)$ rounds, with guarantees on per-round worst-case work and latency. In fact, upon careful analysis, we were able to prove in Section~\ref{sec:keff} a better bound on the expected work as well: reduces by a factor of $\sqrt{K_{\mathrm{eff}}}$, where $K_{\mathrm{eff}} \in [1,K]$ is the {\em effective number of clients}.

Algorithm~\ref{algo:capqufed} describes the protocol.
The server broadcasts the current model $w^t$. The clients select caps $\bar J_k$. The clients independently call \qmepp with their respective QSGOs $O_{f_k\mid w^t}$ (the oracle $O_{f_k}$ with its model register fixed at $w^t$) and obtain an estimate for the local gradient $g_k^t$. The server computes the weighted average of these estimates to compute weights for the next SGD iteration. This constitutes an SGD step. 

\begin{lemma}
    \label{lem:latency-capped-client}
Fix a round $t$ of Algorithm~\ref{algo:capqufed} and write
$\E_t[\cdot]=\E[\cdot\mid w^t]$. Suppose the clients make conditionally
independent \qmepp{} calls with targets $0<\epsilon_k\leq\sigma_k$
and caps $\bar J_k\geq1$. With $s_{k,j}=(\epsilon_k/10)2^{-3j/4}$ as
in~\eqref{eq:target-error}, the server average $g^t=\sum_k p_k g_k^t$ satisfies
\[
   \E_t\|g^t-\nabla f(w^t)\|^2 \leq V+\beta^2,\qquad \text{where, }
   V=\sum_k p_k^2\epsilon_k^2,\quad \beta=\sum_k p_k s_{k,\bar J_k}.
\]
\end{lemma}
\begin{proof}
Let $e_k=g_k^t-\nabla f_k(w^t)$ and $b_k=\E_t[e_k]$.
Lemma~\ref{lem:qmepp-bias-variance} with $s=\epsilon_k$ and $\bar J=\bar J_k$
gives $\E_t\|e_k\|^2\leq\epsilon_k^2$ and $\|b_k\|\leq s_{k,\bar J_k}$.
Since $g^t-\nabla f(w^t)=\sum_k p_k e_k$, conditional independence gives
\[
\begin{aligned}
   \E_t\Big\|\sum_k p_k e_k\Big\|^2
   &=\sum_k p_k^2\E_t\|e_k\|^2
      +\sum_{k\ne\ell}p_kp_\ell\langle b_k,b_\ell\rangle\\
   &\leq\sum_k p_k^2\epsilon_k^2
      +\Big(\sum_k p_k\|b_k\|\Big)^2
   \leq V+\beta^2 .
\end{aligned}
\]
\end{proof}
\subsection{Convergence}
In this section, we state the convergence guarantees for \CapQuFed. The proof is a straightforward adaptation of the standard SGD convergence analysis, using Lemma~\ref{lem:latency-capped-client} to bound the mean-squared error of the server average.
\begin{theorem}\label{thm:capqufed-convergence}
Let $f$ be $L$-smooth and $\Delta=f(w^0)-f^\star<\infty$.
Take the client targets, caps, $V$, and $\beta$ as in Lemma~\ref{lem:latency-capped-client}.
With step size $1/L$ and $\tau$ uniform on $\{0,\ldots,T-1\}$, Algorithm~\ref{algo:capqufed} satisfies
\begin{equation}\label{eq:latency-capped-convergence}
    \E\|\nabla f(w^\tau)\|^2 \leq \frac{2L\Delta}{T}+V+\beta^2 .
\end{equation}
In particular, $\E\|\nabla f(w^\tau)\|^2\leq\epsilon^2$ whenever
\begin{equation}\label{eq:latency-capped-budgets}
    V\leq\epsilon^2/3,\qquad \beta\leq\epsilon/\sqrt3,\qquad
    T\geq\max\{1,\lceil6L\Delta/\epsilon^2\rceil\}.
\end{equation}
\end{theorem}

\begin{proof}
Fix $w=w^t$. Smoothness at $w^{t+1}=w-g^t/L$ gives
\[
  \E[f(w^{t+1})\mid w]\leq f(w)
  -\frac{\|\nabla f(w)\|^2}{2L}
  +\frac{\E[\|g^t-\nabla f(w)\|^2\mid w]}{2L}.
\]
Applying Lemma~\ref{lem:latency-capped-client} to the last numerator,
taking expectation over $w^t$, and rearranging gives
\[
  \E\|\nabla f(w^t)\|^2
  \leq 2L\bigl(\E f(w^t)-\E f(w^{t+1})\bigr)+V+\beta^2 .
\]
Summing over the $T$ rounds and telescoping, gives
\[
\begin{aligned}
  \sum_{t=0}^{T-1}\E\|\nabla f(w^t)\|^2
  &\leq 2L\sum_{t=0}^{T-1}\bigl(\E f(w^t)-\E f(w^{t+1})\bigr)
        +T(V+\beta^2)\\
  &=2L\bigl(f(w^0)-\E f(w^T)\bigr)+T(V+\beta^2)\\
  &\leq 2L\Delta+T(V+\beta^2),
\end{aligned}
\]
where the last inequality uses $f(w^T)\geq f^\star$. Since $\tau$ is
uniform on $\{0,\ldots,T-1\}$ and independent of the iterates,
\[
  \E\|\nabla f(w^\tau)\|^2
  =\frac1T\sum_{t=0}^{T-1}\E\|\nabla f(w^t)\|^2
  \leq\frac{2L\Delta}{T}+V+\beta^2 .
\]
Under~\eqref{eq:latency-capped-budgets}, each term on the right is at
most $\epsilon^2/3$, proving the stated accuracy guarantee.
\end{proof}

Thus, Algorithm~\ref{algo:capqufed} requires $O(\epsilon^{-2})$ rounds to converge.

\subsection{Work and Latency}\label{sec:keff}
The above results suffice to prove worst-case bounds on the work and latency. In this section, we discuss an improvement to Algorithm~\ref{algo:capqufed} on its expected latency. It also allows it to handle one type of data-heterogeneity, i.e., when the clients have highly non-uniform weights. The weights, $p_K$, are typically chosen as the fraction of data samples held by the clients and thus could be far from uniform. 

For uniform weights $p_k=1/K$, it suffices to use a common local target $\epsilon_k=\epsilon$ equal to the target (global) accuracy. 
Lemma~\ref{lem:latency-capped-client} bounds the mean-squared error by
$\epsilon^2/K+\beta^2$ that leads to a bound of $O(\frac{\sigma\sqrt{d}}{\epsilon})$ on the worst-case (and expected) latency. Below, we discuss a better alternative to further reduce the expected latency by a factor of $\sqrt{\keff}$ keeping the worst-case bound unchanged.

Define the effective number of clients as
$K_{\mathrm{eff}}=(\sum_k p_k^2)^{-1}$. Observe that $\keff=K$ for uniform weights.

To reduce expected latency, the idea is to set
\begin{align}
    \label{eq:targetchoice}
    \epsilon_k = \epsilon\sqrt{\frac{K_{\mathrm{eff}}}{3}}   
\end{align}
\begin{align}
    \label{eq:capchoice}
    \bar J_k&= \max\left\{1,
        \left\lceil \frac{4}{3}\log_2
        \frac{\sqrt{3}\epsilon_k}{10\epsilon} \right\rceil
    \right\}
    = \max\left\{1,
        \left\lceil \frac{4}{3}\log_2
        \frac{\sqrt{\keff}}{10} \right\rceil
    \right\}.
\end{align}
provided $\epsilon\leq\min_k\sigma_k$, instead of using targets of order $\epsilon$.
These choices give
$V=\sum_k p_k^2\epsilon_k^2=\epsilon^2/3$ and
$\beta = \sum_k p_k s_{k,\bar J_k}\leq\epsilon/\sqrt3$,
with $\bar J_k=\mathcal O(1+\log K_{\mathrm{eff}})$.
Thus, according to Theorem~\ref{thm:capqufed-convergence}, $T=\max\{1,\lceil6L\Delta/\epsilon^2\rceil\}$
ensures $\E\|\nabla f(w^\tau)\|^2\leq\epsilon^2$.

\paragraph{}We will now discuss the effect on query complexity, thereby affecting work and latency. Let $Q_k$ denote the number of oracle queries made during the \qmepp call of the $k$-th client in any round.
With $G=\sigma_k$ and $s=\epsilon_k$, Lemma~\ref{lem:qmepp-bias-variance}
bounds the number of queries in each round. We use the fact that $2^{3\bar J_k/4}=\mathcal O(\sqrt{K_{\mathrm{eff}}})$.
\[
    \E[Q_k]=\widetilde{\mathcal O}\!\left(
        \frac{\sigma_k\sqrt d}{\epsilon_k}\right)
        =\widetilde{\mathcal O}\!\left(
        \frac{\sigma_k\sqrt d}{\epsilon \sqrt{\keff}}\right),
    \quad
    Q_k=\widetilde{\mathcal O}\!\left(
        \frac{2^{3\bar J_k/4}\sigma_k\sqrt d}{\epsilon_k}\right)    =\widetilde{\mathcal O}\!\left(
        \frac{\sigma_k\sqrt d}{\epsilon}
    \right)
\]

This bound on the query complexity per client per round immediately gives a bound on the total work as shown in Table~\ref{tab:intro-resources} by choosing $\sigma = \max_k\sigma_k$.

Since latency is defined as the maximum waiting time of any client, and we assume a common start time and a fixed time for the QSGO calls, the above bounds also translate to bounds on the expected and worst-case latency.

\begin{corollary}\label{cor:qfedsdg}
Choose the parameters of Algorithm~\ref{algo:capqufed} as given in equations~\ref{eq:targetchoice}, \ref{eq:capchoice}, $T=\max\{1,\lceil6L\Delta/\epsilon^2\rceil\}$. Denoting $\sigma = \max_k \sigma_k$, we get the following per-round bounds.
\begin{itemize}
    \item Expected work: $\widetilde{\mathcal O}\!\left(
        \frac{\sigma\sqrt d}{\epsilon \sqrt{\keff}}\right),$
    \item Worst-Case work: $\widetilde{\mathcal O}\!\left(
        \frac{\sigma\sqrt d}{\epsilon}\right)$,
    \item Latency is upper bounded by worst-case work.
\end{itemize}
\end{corollary}

The single call to \qmepp could be replaced by a single call to \qmep. However, by doing that we cannot allow the clients to set their individual $\bar{J}$ to higher targets. The single call to \qmep suffices to preserve the asymptotic convergence guarantees if all the clients choose their error target to be the stationarity target $\epsilon$. But with \qmepp we observe that clients can choose to obtain their gradient estimates at higher variance; due to independence, averaging across clients reduces the variance of the server's estimate by $\keff$.

\section{Secure Aggregation}

The previous sections focused on optimization speedups and
bounds on computation and waiting times. We now consider
privacy against an honest-but-curious server: the server
executes the protocol correctly but attempts to infer
information about individual clients' data from its
observations. Even when communication channels are protected,
sending individual gradient estimates to the server can
expose information through attacks such as gradient
inversion~\cite{li_privacy-preserving_2024}.

We consider an aggregation protocol based on the distributed
phase accumulation construction of Grover~\cite{Grover}.
Related protocols using shared entanglement for gradient
aggregation have also been
proposed~\cite{li_privacy-preserving_2024}.
The construction encodes the weighted aggregate in the phase
of a GHZ state, allowing the server to estimate it without
receiving the individual classical vectors.
We assume that fresh GHZ states are pre-shared between the
server and clients during preprocessing; the online
aggregation protocol requires only classical
communication.

\subsection{Aggregation Protocol}

At iteration $t$, client $k$ holds its realized classical
estimate $g_k^t$, and the server requires
$g^t=\sum_k p_k g_k^t$.
We assume a known bound $B>0$ such that
$|g_\ell^t|\leq B$ almost surely for every coordinate and
iteration. This additional range assumption ensures that
the aggregate can be encoded in a phase and decoded uniquely.

Set $\lambda=\pi/(4B)$.
For each coordinate $\ell$ and repetition, the parties use
a fresh preshared $(K+1)$-qubit GHZ state, with one qubit
held by the server and one by each client.
Client $k$ applies the phase gate
$\operatorname{diag}(1,e^{\mathrm{i}\lambda p_k g_{k,\ell}^t})$
to its qubit. The resulting joint state is
\[
    \frac{
        \ket0_S\ket0^{\otimes K}
        +e^{\mathrm{i}\omega_\ell^t}
         \ket1_S\ket1^{\otimes K}
    }{\sqrt2},
    \qquad
    \omega_\ell^t=\lambda\sum_k p_k g_{k,\ell}^t
                =\lambda g_\ell^t.
\]
Each client measures its qubit in the Hadamard basis
$\{\ket+,\ket-\}$ and sends the outcome $b_k$ to
the server, using $0$ for $\ket+$ and $1$ for $\ket-$.
Writing $s=\bigoplus_k b_k$, the normalized server state
conditional on these outcomes is
$(\ket0+(-1)^s e^{\mathrm{i}\omega_\ell^t}\ket1)/\sqrt2$.
The server applies $Z^s$, obtaining
$\ket{\psi_{\omega_\ell^t}}
=(\ket0+e^{\mathrm{i}\omega_\ell^t}\ket1)/\sqrt2$.

The server measures Pauli $Y$, obtaining outcome $+1$
with probability $(1+\sin\omega_\ell^t)/2$.
Since $|\omega_\ell^t|\leq\pi/4$, this probability uniquely
determines the signed phase.
Following the repeated-measurement
approach~\cite{li_privacy-preserving_2024},
the server averages $R$ independent outcomes, clips the
empirical mean to the range $[-1/\sqrt2,1/\sqrt2]$ if it falls outside, and applies
inverse-sine decoding followed by division by $\lambda$.
Each repetition uses a fresh GHZ state and the same
realized client estimates.
The resulting coordinate estimate satisfies
\[
    \E[(\widetilde g_\ell^t-g_\ell^t)^2\mid w^t,g^t]
    \leq\frac{2}{\lambda^2R}
    =\frac{32B^2}{\pi^2R}.
\]
This follows from the $1/R$ variance bound for the sample
mean and the $\sqrt2$-Lipschitz continuity of $\arcsin$
on the decoding interval.
Thus $R=\mathcal O( 1/\phi^2)$ copies suffice for
per-coordinate root-mean-square error at most $\phi$,
without additional QSGO queries.

\paragraph{Effect on convergence}
Define the aggregation error $e_t=\widetilde g^t-g^t$.
The error relative to the true gradient decomposes as
$\widetilde g^t-\nabla f(w^t)
=(g^t-\nabla f(w^t))+e_t$.
Lemma~\ref{lem:latency-capped-client} bounds the conditional mean-squared
error of the first term by $V+\beta^2$.
Summing the coordinate bounds gives
$\E[\|e_t\|^2\mid w^t]\leq d\phi^2$.

Writing $b_t^{\mathrm{agg}}=\E[e_t\mid w^t]$ and
$B_t=\E[g^t\mid w^t]-\nabla f(w^t)$, the total bias is
\[
    \E[\widetilde g^t\mid w^t]-\nabla f(w^t)
    =B_t+b_t^{\mathrm{agg}},
    \qquad
    \|B_t+b_t^{\mathrm{agg}}\|
    \leq\beta+\sqrt d\,\phi.
\]
Here the client bias bounds give $\|B_t\|\leq\sum_k p_k s_{k,\bar J_k}=\beta$,
and Jensen's inequality gives
$\|b_t^{\mathrm{agg}}\|\leq\sqrt d\,\phi$.

The aggregation error may depend on $g^t$,
so conditional Cauchy--Schwarz gives
\[
    \E[\|\widetilde g^t-\nabla f(w^t)\|^2\mid w^t]
    \leq\bigl(\sqrt{V+\beta^2}+\sqrt d\,\phi\bigr)^2.
\]
Using the same step size $1/L$ and descent argument as in
Theorem~\ref{thm:capqufed-convergence}, we obtain
\[
    \E\|\nabla f(w^\tau)\|^2
    \leq\frac{2L\Delta}{T}
       +\bigl(\sqrt{V+\beta^2}+\sqrt d\,\phi\bigr)^2.
\]
Choosing the local targets and caps so that
$V+\beta^2\leq\epsilon^2/6$, taking
$\phi=\epsilon/\sqrt{6d}$, and retaining
$T=\max\{1,\lceil6L\Delta/\epsilon^2\rceil\}$
ensures $\E\|\nabla f(w^\tau)\|^2\leq\epsilon^2$.

Let's discuss the impact on client privacy. 
The clients' measurement outcome string is uniformly
distributed and independent of their realized gradient
estimates. An observer with access only to these communicated
bits therefore obtains no information about the gradients.
Any two collections
of client estimates with the same weighted aggregate induce
identical distributions of the server's view.
Thus, the protocol reveals no information about individual
estimates beyond what is available from the aggregate and
the server's prior information. 

Treating $B$ as fixed and choosing
$\phi=\epsilon/\sqrt{6d}$ gives
$R=\mathcal O(d/\epsilon^2)$ samples per coordinate.
Each SGD round consumes
$dR=\mathcal O(d^2/\epsilon^2)$ preshared GHZ states
and requires the same number of classical return bits
per client. Over $T$ iterations, the total online return
communication is $\mathcal O(TKdR)$, which is
$\mathcal O(\epsilon^{-4})$ for fixed $K,d,B$ and fixed
positive $L\Delta$.

\section{Conclusion}
This paper extends quantum speedups for centralised stochastic optimisation to the federated setting. Our important observation is that quantum communication is not necessary to achieve asymptotic improvements in query complexity for stochastic gradient oracles. We also provide bounds on the metrics that are important in a federated setup, such as communication, latency, and privacy. At the core of our algorithm are a bespoke quantum mean estimation and a distributed addition protocol.
Since no qubits are transmitted in our \CapQuFed+SA algorithm, it is suited for the current regime of stand-alone quantum computers accessible over the internet.

\bibliography{refs}
\appendix
\clearpage
\section*{Appendix}

In the Classical Server+Client VR setting of Table~\ref{tab:intro-resources},
each client uses $\widetilde{\mathcal O}(\sigma\sqrt d/\epsilon)$ queries
per round in expectation. Conditional on the sampled level $J_k=j$, its
query cost is $\widetilde{\mathcal O}(2^{3j/4}\sigma\sqrt d/\epsilon)$.
The geometric levels are unbounded, so the worst-case latency is unbounded.
We show that the expected round latency is
$\widetilde{\mathcal O}(K^{3/4}\sigma\sqrt d/\epsilon)$.

\begin{theorem}\label{thm:maximum-client-level}
Let $X_1,\dots,X_K$ be $K$ random variables defined as
$X_k=2^{3J_k/4}$, where the $J_k\sim\mathrm{Geom}(1/2)$ are independent
and $\Pr(J_k=j)=2^{-j}$ for $j\geq1$. Define
$Y=\max_{k\in[K]}X_k$. Then $\E[Y]=\Theta(K^{3/4})$.
\end{theorem}

\begin{proof}
For $y\geq1$,
\[
    \Pr(X_k>y)
    =\Pr\!\left(J_k>\tfrac{4}{3}\log_2 y\right)
    =2^{-\lfloor(4/3)\log_2 y\rfloor}.
\]
Thus $y^{-4/3}\leq\Pr(X_k>y)\leq2y^{-4/3}$.

Set $y_0=K^{3/4}$. By the union bound,
$\Pr(Y>y)\leq\min\{1,2Ky^{-4/3}\}$.
We split the tail integral at $y_0$, since for $y\leq y_0$ the trivial
bound of $1$ suffices on the probability, and obtain
\[
    \E[Y]
    =\int_0^\infty \Pr(Y>y)\,dy \leq \int_0^{y_0}dy + \int_{y_0}^\infty 2Ky^{-4/3}dy
\]
Thus, we get 
\[
    \E[Y] \le y_0 + 2K\int_{y_0}^\infty y^{-4/3}dy = y_0 + 6Ky_0^{-1/3} = 7K^{3/4}
\]
For the lower bound, $\Pr(X_k>y_0)\geq y_0^{-4/3}=1/K$.
By independence,
\[
    \Pr(Y>y_0)
    =1-\prod_{k=1}^K\Pr(X_k\leq y_0)
    \geq1-\left(1-\frac1K\right)^K
    \geq1-e^{-1}.
\]
Hence $\E[Y]\geq y_0\Pr(Y>y_0)\geq(1-e^{-1})K^{3/4}$.
Combining the two bounds proves the claim.\hfill \qed
\end{proof}

\begin{corollary}
\label{cor:latency}
Consider a round $t$ of Classical Server+Client VR in
Table~\ref{tab:intro-resources}, with common variance bound $\sigma^2$
and local accuracy target $\epsilon$. Let $Q_k^t$ count the oracle
queries made by client $k$ in round $t$, and let
$S_t=\max_{k\in[K]}Q_k^t$ denote the round completion time.
If the clients independently draw their levels $J_k\sim\mathrm{Geom}(1/2)$
and, conditional on $J_k=j$,
\[
    Q_k^t=\widetilde{\mathcal O}\!\left(
        2^{3j/4}\frac{\sigma\sqrt d}{\epsilon}
    \right),
\]
then the expected round latency satisfies
\[
    \E[S_t]=\widetilde{\mathcal O}\!\left(
        K^{3/4}\frac{\sigma\sqrt d}{\epsilon}
    \right).
\]
\end{corollary}

\end{document}